\documentclass[aps,prl,reprint,superscriptaddress,longbibliography,amsmath,amssymb,floatfix,raggedbottom]{revtex4-2}
\usepackage[utf8]{inputenc}
\usepackage{graphicx}
\usepackage{bm}
\usepackage[colorlinks=true,
            linkcolor=black,
            citecolor=blue,
            urlcolor=blue]{hyperref}
\AddToHook{env/equation/begin}{%
  \setlength{\abovedisplayskip}{5pt}%
  \setlength{\belowdisplayskip}{5pt}%
  \setlength{\abovedisplayshortskip}{5pt}%
  \setlength{\belowdisplayshortskip}{5pt}%
}
\makeatletter
\def\@floatselect@sw@mlt#1{%
  \@if@notdblfloat{#1}{%
    \@ifnum{\pagegrid@cur=\@ne}%
  }{\false@sw}%
}
\makeatother
\begin{document}
\title{Chiral Altermagnetism in V\textsubscript{1/3}NbS\textsubscript{2}}
\author{Yun Chen}
\affiliation{Aiiso Yufeng Li Family Department of Chemical and Nano Engineering,
University of California San Diego, La Jolla, CA, 92093-0448, USA}
\author{Kesong Yang}
\email{kesong@ucsd.edu}
\affiliation{Aiiso Yufeng Li Family Department of Chemical and Nano Engineering,
University of California San Diego, La Jolla, CA, 92093-0448, USA}
\begin{abstract}
Chiral altermagnetism introduces crystal handedness as an additional degree of freedom for controlling altermagnetic properties. Magnetic intercalated transition-metal dichalcogenides, T\textsubscript{1/3}MX\textsubscript{2}, offer a promising platform for realizing chiral altermagnetism. However, their chiral crystal symmetry also permits the Dzyaloshinskii--Moriya interaction (DMI), leading to competition between collinear altermagnetism and helimagnetism. Here, we reveal that a sixfold basal-plane magnetic anisotropy in T\textsubscript{1/3}MX\textsubscript{2} plays a decisive role in this competition, suppressing helimagnetism and stabilizing collinear altermagnetism when the DMI is sufficiently weak, as exemplified by V\textsubscript{1/3}NbS\textsubscript{2}. We further investigate the chirality dependence of electronic and magneto-optical responses, including the anomalous, spin, and orbital Hall conductivities, the Rashba--Edelstein effect, and the Kerr and Faraday effects. Our results reveal distinct responses upon the reversal of crystal handedness, establishing crystal chirality as an effective control parameter for altermagnetic functionalities.
\end{abstract}
\maketitle

Altermagnetism has emerged as a third distinct class of collinear magnetism, characterized by fully compensated magnetic moments and momentum-dependent spin splitting~\cite{ref01,ref02}. This unique combination enables ferromagnet-like spin-dependent transport while retaining the negligible stray fields and ultrafast spin dynamics of antiferromagnets, making altermagnets promising for spintronic applications~\cite{ref03,ref04}. Chirality, characterized by the absence of improper spatial symmetries, is widespread in nature~\cite{ref05,ref06}. The coexistence of altermagnetism and structural chirality gives rise to an emerging subclass of altermagnets known as chiral altermagnets, in which crystal handedness provides an additional degree of freedom for controlling spin-dependent electronic and transport properties~\cite{ref04,ref07}. Very recently, the semiconducting metal--organic framework K[Co(HCOO)\textsubscript{3}] was proposed as a candidate for chiral altermagnetism, opening a new direction in altermagnetic materials research~\cite{ref04}. Its semiconducting nature, however, may limit its utility for exploring chirality-dependent electrical transport. The identification of alternative materials platforms, particularly those with metallic conductivity, is thus desired.

\begin{figure}[t]
\centering
\includegraphics[width=0.85\columnwidth]{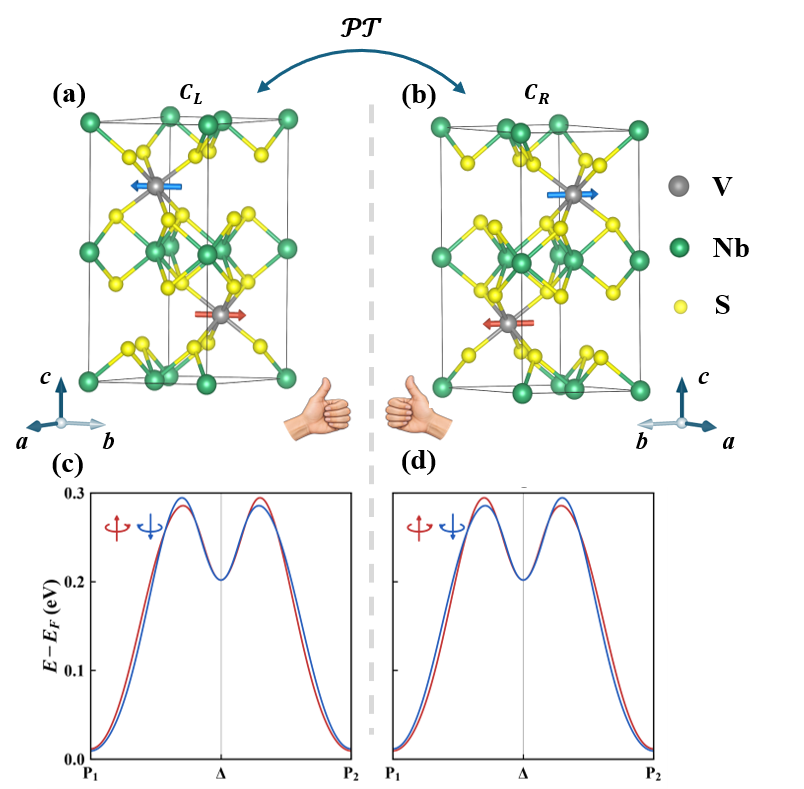}
\caption{\textbf{Crystal, magnetic, and electronic structures of chiral V}\textbf{\textsubscript{1/3}}\textbf{NbS}\textbf{\textsubscript{2}}\textbf{.} (a, b) Crystal and magnetic structures of the (a) left-handed (\textit{C}\textit{\textsubscript{L}}) and (b) right-handed (\textit{C}\textit{\textsubscript{R}}) enantiomers. Red and blue arrows indicate the antiparallel magnetic moments of V atoms. (c, d) Selected spin-resolved electronic bands of the (c) left-handed and (d) right-handed enantiomers along the momentum-space path P\textsubscript{1}--\ensuremath{\Delta}--P\textsubscript{2}, highlighting the chirality-dependent altermagnetic spin splitting. Red and blue curves represent opposite spin channels.}
\label{fig:1}
\end{figure}

Quasi-two-dimensional magnetic intercalated TMDs, T\textsubscript{1/3}MX\textsubscript{2} (T denotes the intercalated magnetic ion, M = Nb or Ta, and X = S or Se), provide a promising platform for realizing chiral altermagnetism, owing to their intrinsic structural chirality~\cite{ref04,ref08,ref09,ref10,ref11,ref12,ref13,ref14,ref15,ref16,ref17}. Crystallizing in the chiral space group P6\textsubscript{3}22, these compounds can host collinear altermagnetic order, as exemplified by V\textsubscript{1/3}NbS\textsubscript{2}~\cite{ref13,ref14,ref15,ref16,ref17} and Ni\textsubscript{1/3}TaS\textsubscript{2}~\cite{ref12,ref18}. Of particular interest is V\textsubscript{1/3}NbS\textsubscript{2}, whose in-plane Néel order allows a nonzero anomalous Hall response~\cite{ref14,ref15,ref16,ref17}. However, the chiral crystal symmetry also permits a Dzyaloshinskii--Moriya interaction (DMI) that favors the twisting of in-plane magnetic moments, introducing an intrinsic competition between collinear altermagnetism and helimagnetism~\cite{ref09,ref10,ref11,ref12,ref19,ref20}. Indeed, DMI-driven helical and double-helical magnetic orders have been identified in Cr\textsubscript{1/3}NbS\textsubscript{2}~\cite{ref09,ref19,ref21,ref22} and Ni\textsubscript{1/3}NbS\textsubscript{2}~\cite{ref12,ref23}, respectively. Notably, V\textsubscript{1/3}NbS\textsubscript{2} and Ni\textsubscript{1/3}NbS\textsubscript{2} share similar magnetic interactions, including ferromagnetic intralayer exchange, antiferromagnetic interlayer exchange, and easy-plane magnetic anisotropy, yet exhibit strikingly different magnetic ground states: collinear altermagnetic order in V\textsubscript{1/3}NbS\textsubscript{2} and double-helical order in Ni\textsubscript{1/3}NbS\textsubscript{2}~\cite{ref12,ref15,ref17}. This contrast raises a fundamental question: What stabilizes collinear altermagnetism against the twisting tendency of DMI in V\textsubscript{1/3}NbS\textsubscript{2}?

In this Letter, we uncover the microscopic mechanism governing the competition between collinear altermagnetism and helimagnetism in magnetic intercalated TMDs through first-principles calculations. We reveal that a weak sixfold in-plane magnetic anisotropy, commonly present in T\textsubscript{1/3}MX\textsubscript{2} compounds, plays a decisive role in determining the magnetic ground state. While this anisotropy is overwhelmed by DMI in helimagnetic Cr- and Ni-intercalated compounds, the exceptionally weak DMI in V\textsubscript{1/3}NbS\textsubscript{2} allows the anisotropy to suppress helical order and stabilize collinear antiferromagnetism. Using V\textsubscript{1/3}NbS\textsubscript{2} as a representative system that hosts a metallic chiral altermagnetic state, we study the chirality dependence of electronic and magneto-optical responses, including the anomalous, spin, and orbital Hall conductivities, the Rashba--Edelstein effect, and the Kerr and Faraday effects. Moreover, we demonstrate that these electronic and magneto-optical responses can be further tuned by reorienting the in-plane Néel vector. Together, our findings elucidate the microscopic origin of collinear altermagnetism in V\textsubscript{1/3}NbS\textsubscript{2} and identify crystal handedness and Néel-vector orientation as complementary degrees of freedom for controlling electronic and magneto-optical responses.

For layered magnets with intralayer ferromagnetic order and easy-plane anisotropy, the magnetic structure can be effectively mapped onto a one-dimensional spin chain along the stacking direction~\cite{ref19}. In addition to the easy-plane anisotropy, the hexagonal crystal symmetry of T\textsubscript{1/3}MX\textsubscript{2} compounds allows a magnetic anisotropy with sixfold symmetry within the basal plane, which can be expressed as \(\sum_{n=1}^{\infty} K_nS^2[\cos(6n\theta)-1]\)~\cite{ref24}. By incorporating this in-plane magnetic anisotropy together with exchange coupling and DMI, the magnetic energy of the effective one-dimensional spin chain can be written as
\begingroup
\setlength{\abovedisplayskip}{5pt}
\setlength{\belowdisplayskip}{5pt}
\setlength{\abovedisplayshortskip}{5pt}
\setlength{\belowdisplayshortskip}{5pt}
\setlength{\multlinegap}{3pt}
\setlength{\multlinetaggap}{3.5pt}
\thinmuskip=2mu\medmuskip=2mu\thickmuskip=3mu
\begin{multline}
E_m=\sum_i\Biggl[-J^{\parallel}S^2\cos(\theta_{i+1}-\theta_i)\\
-D_zS^2\sin(\theta_{i+1}-\theta_i)
+\sum_{n=1}^{\infty}K_nS^2\cos(6n\theta_i)\Biggr].
\label{eq:spin-chain}
\end{multline}
\endgroup
Here, \(J^{\parallel}\) represents the interlayer exchange coupling, \(D_z\) is the out-of-plane component of the DMI vector, and \(\theta_i\) denotes the in-plane orientation of the magnetic moments in layer \(i\). The reference direction \(\theta=0^\circ\) is chosen along one of the diagonals of the hexagonal lattice. Exchange coupling and magnetic anisotropy jointly drive the spins toward collinear order, whereas DMI promotes helical magnetic order. This competition gives rise to a critical DMI strength \(D_c\), given by
\begin{equation}
\thinmuskip=2mu\medmuskip=2mu\thickmuskip=3mu
D_c\simeq\frac{\sqrt{2\lvert J^{\parallel}\rvert}}{2\pi}
\int_0^{2\pi}\!\sqrt{\left|\sum_{n=1}^{\infty}K_n[\cos(6n\theta)-1]\right|}\,\mathrm{d}\theta.
\label{eq:critical-dmi}
\end{equation}
For \(\lvert D_z\rvert<D_c\), magnetic anisotropy suppresses DMI-induced helical order and stabilizes a collinear magnetic state, whereas for \(\lvert D_z\rvert>D_c\), helical magnetic order emerges. The detailed derivation can be found in the \textbf{Supporting Information}.

We next performed first-principles density functional theory (DFT) calculations to determine the in-plane anisotropy coefficients \(K_nS^2\). Our calculations show that V\textsubscript{1/3}NbS\textsubscript{2}, Cr\textsubscript{1/3}NbS\textsubscript{2}, and Ni\textsubscript{1/3}NbS\textsubscript{2} indeed exhibit a sixfold in-plane anisotropy, as shown in Fig.~S1 of the \textbf{Supporting Information}. Our calculations show that the critical DMI strengths \(D_c\) in all three compounds are on the order of \(10\,\mu\mathrm{eV}\), as summarized in Table~\ref{tab:magnetic}. In Ni\textsubscript{1/3}NbS\textsubscript{2} and Cr\textsubscript{1/3}NbS\textsubscript{2}, the DMI strengths are substantially larger than their respective \(D_c\), and thus the in-plane magnetic anisotropy has a negligible effect on their helical spin textures~\cite{ref19}. In contrast, the much weaker DMI in V\textsubscript{1/3}NbS\textsubscript{2} falls below its \(D_c\), allowing the in-plane magnetic anisotropy to suppress DMI-induced helical order and stabilize a collinear magnetic state. Our calculations thus elucidate why Ni\textsubscript{1/3}NbS\textsubscript{2} and Cr\textsubscript{1/3}NbS\textsubscript{2} exhibit helimagnetism, whereas V\textsubscript{1/3}NbS\textsubscript{2} exhibits a collinear antiferromagnetic ground state. Furthermore, the small energy scale of the in-plane magnetic anisotropy suggests that the Néel vector in V\textsubscript{1/3}NbS\textsubscript{2} can be easily reoriented by external magnetic fields.

\begin{table*}[t]
\caption{\textbf{Magnetic interaction parameters and corresponding magnetic ground states of V\textsubscript{1/3}NbS\textsubscript{2}, Cr\textsubscript{1/3}NbS\textsubscript{2}, and Ni\textsubscript{1/3}NbS\textsubscript{2}.} \(K_nS^2\) (\(n=1,2,3,4\)) denotes the coefficient of the \(n\)th harmonic of the sixfold in-plane magnetic anisotropy. All parameters are given in \(\mu\mathrm{eV}\) except \(J^{\parallel}S^2\), which is given in meV.}
\label{tab:magnetic}
\begin{ruledtabular}
\begin{tabular}{lcccccccl}
 & \(J^{\parallel}S^2\) & \(D_zS^2\) & \(K_1S^2\) & \(K_2S^2\) & \(K_3S^2\) & \(K_4S^2\) & \(D_c S^2\) & Ground State \\
\hline
\textbf{V\textsubscript{1/3}NbS\textsubscript{2}}  & \(-2.67\) & \(22\)  & \(+0.409\) & \(-0.024\) & \(-0.002\) & \(-0.004\) & \(39.80\) & Altermagnetic \\
\textbf{Ni\textsubscript{1/3}NbS\textsubscript{2}} & \(-7.67\) & \(707\) & \(+0.134\) & \(-0.006\) & \(-0.000\) & \(-0.000\) & \(39.50\) & Double Helimagnetic \\
\textbf{Cr\textsubscript{1/3}NbS\textsubscript{2}} & \(8.71\)  & \(655\) & \(-0.131\) & \(-0.011\) & \(-0.001\) & \(-0.003\) & \(46.07\) & Helimagnetic \\
\end{tabular}
\end{ruledtabular}
\end{table*}

Owing to its structural chirality, V\textsubscript{1/3}NbS\textsubscript{2} exists in two enantiomorphic forms, \({C}_{L}\) and \({C}_{R}\), as shown in \textbf{Figs.~\ref{fig:1}(a) }and \textbf{1(b)}. These two enantiomorphs can be mapped onto each other by the combined \(\mathcal{PT}\) operation, which reverses the crystal chirality while preserving the Néel vector, \(\left( {C}_{L},\mathbf{L}\right) \overset{\mathcal{PT}}{\longleftrightarrow}\left( {C}_{R},\mathbf{L}\right) .\) Within each enantiomorph, the two antiparallel spin sublattices are related by the spin-group symmetry operation [C\textsubscript{2}\ensuremath{\parallel}C\textsubscript{6z}t], but not by spatial inversion or pure translation, thereby satisfying the symmetry criterion for altermagnetism~\cite{ref01,ref02}. The altermagnetic character of V\textsubscript{1/3}NbS\textsubscript{2} is further confirmed by our first-principles electronic structure calculations, which reveal characteristic momentum-dependent spin splitting. Additionally, reversing the crystal handedness reverses the spin polarization of the electronic band, as illustrated in \textbf{Figs.~\ref{fig:1}(c) }and \textbf{1(d)}. This is because reversing the crystal handedness corresponds to a \(\mathcal{PT}\) operation, which preserves the crystal momentum \(\mathbf{k}\) but reverses spin, thereby leaving the band dispersions unchanged while reversing their spin polarizations.

\begin{figure}[t]
\centering
\includegraphics[width=0.95\columnwidth]{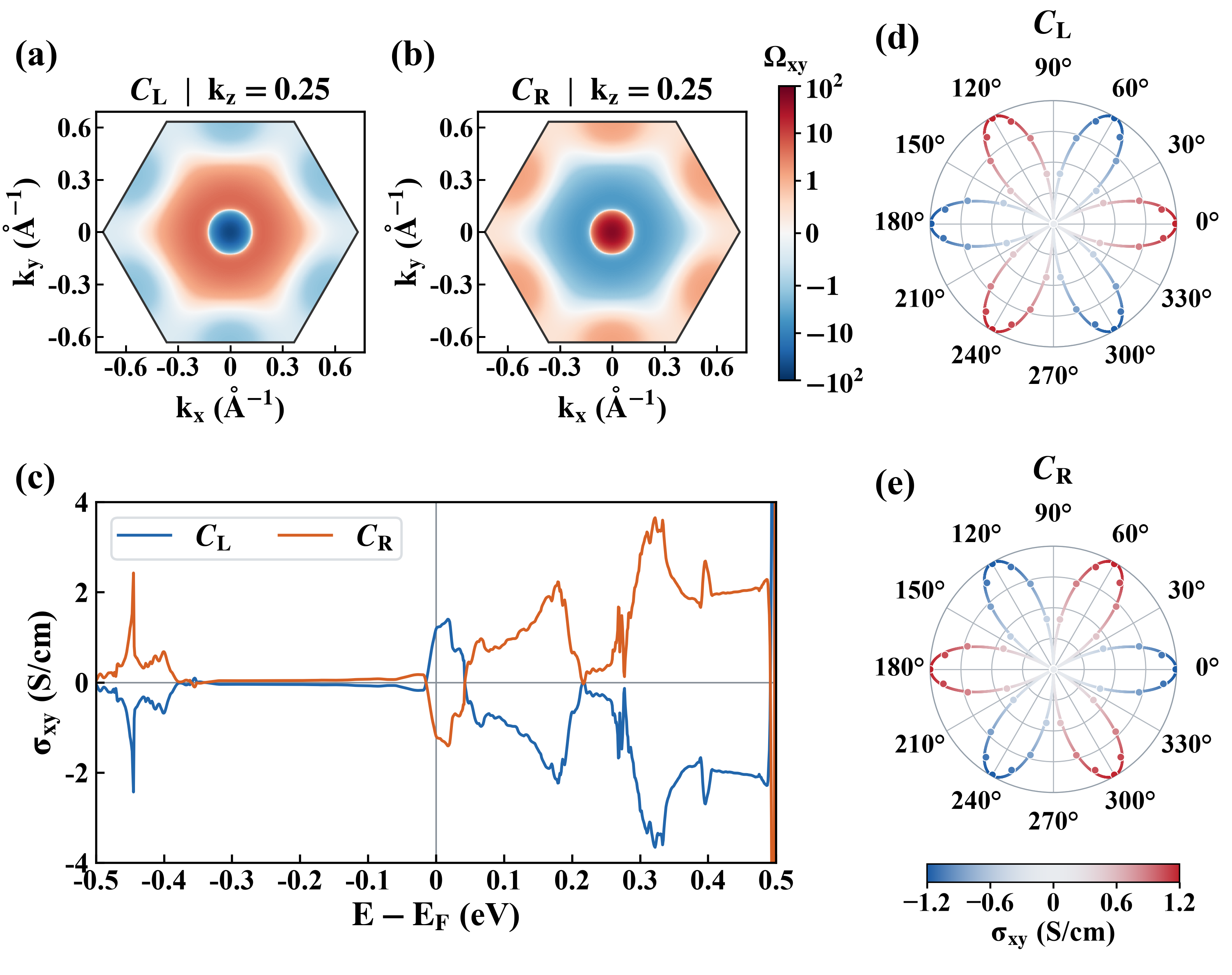}
\caption{\textbf{Chirality-dependent anomalous Hall response in V}\textbf{\textsubscript{1/3}}\textbf{NbS}\textbf{\textsubscript{2}}\textbf{.} (a,b) Momentum-space distributions of the anomalous Hall Berry curvature \(\Omega_{xy}\) (in \(\text{\AA}^2/\hbar^2\)) in the \({k}_{z}=0.25\) plane for the left- and right-handed enantiomers, respectively. (c) Anomalous Hall conductivity (AHC), \({\sigma }_{xy}\), as a function of energy relative to the Fermi level (\(E_F\)). (d,e) Angular dependence of \({\sigma }_{xy}\,\) on the in-plane Néel-vector orientation for the left- and right-handed enantiomers, respectively.}
\label{fig:2}
\end{figure}

We next examine the chirality-dependent electronic and magneto-optical responses, including anomalous, spin, and orbital Hall conductivities, the Rashba--Edelstein effect, and the Kerr and Faraday effects. The anomalous Hall effect provides an electrical means of probing magnetic order and serves as an important signature distinguishing altermagnets from conventional collinear antiferromagnets~\cite{ref25,ref26,ref27}. In chiral altermagnets, crystal handedness introduces an additional degree of freedom for controlling this response. The anomalous Hall conductivity (AHC) is determined by the Brillouin-zone integral of the Berry curvature over occupied electronic states. The band-resolved Berry curvature is given by \cite{ref28,ref29}
\begin{equation}
{{\Omega }^{A}}_{n,ij}\left( \mathbf{k},\theta \right) =-2\operatorname{Im}  \sum_{m\ne n} \frac{\left\langle n\left| {\hat{v}}_{i}\right| m\right\rangle \left\langle m\left| {\hat{v}}_{j}\right| n\right\rangle }{{\left( {\varepsilon }_{n}-{\varepsilon }_{m}\right) }^{2}},
\label{eq:berry-ahc}
\end{equation}
Here \({\hat{v}}_{i}\) and \({\hat{v}}_{j}\) are the velocity operators along the \(i\) and \(j\) directions, corresponding to the induced current and applied electric field, respectively; \({\varepsilon }_{n}\) and \({\varepsilon }_{m}\) are the electronic eigenenergies, and \(\theta\) denotes the in-plane orientation angle of the Néel vector.

Since the two crystal enantiomers are related by the antiunitary \(\mathcal{PT}\) operation, \(\left( {C}_{L},\mathbf{L}\right) \overset{\mathcal{PT}}{\longleftrightarrow}\left( {C}_{R},\mathbf{L}\right)\), reversing the crystal handedness changes the sign of the imaginary part of the velocity matrix-element product, \(\operatorname{Im} \left( \left\langle n\left| {\hat{v}}_{i}\right| m\right\rangle \left\langle m\left| {\hat{v}}_{j}\right| n\right\rangle \right)\). Consequently, the Berry curvature reverses sign at every momentum, \({\Omega }_{n,ij}^{A,{C}_{L}}\left( \mathbf{k},\theta \right) =-{\Omega }_{\bar{n},ij}^{A,{C}_{R}}\left( \mathbf{k},\theta \right)\), as illustrated in Figs.~\ref{fig:2}(a) and 2(b). This leads to a sign reversal of the AHC between the two enantiomers, \({\sigma }_{ij}^{A}\left( {C}_{L},\theta \right) =-{\sigma }_{ij}^{A}\left( {C}_{R},\theta \right) ,\) as shown in Fig.~\ref{fig:2}(c).

The in-plane alignment of the antiparallel magnetic moments in V\textsubscript{1/3}NbS\textsubscript{2} preserves the \({g}_{2z}\) symmetry, which permits only one independent AHC component, \mbox{\({\sigma }_{xy}^{A}=-{\sigma }_{yx}^{A}\)}. When the Néel vector is aligned along a diagonal of the hexagonal lattice (\(\theta=60^\circ n\)), our first-principles calculations yield a magnitude of \({\sigma }_{xy}^{A}\) of approximately 1.2 S/cm, in good agreement with the experimental value of 1.5 S/cm~\cite{ref15}. The AHC can be tuned by rotating the Néel vector within the \textit{ab}-plane using an external magnetic field. The sixfold screw operation \({g}_{6z}\) imposes a 120\ensuremath{^{\circ}} periodicity on \({\sigma }_{xy}^{A}\left( \theta \right)\), while the symmetry \({g}_{2y}\) requires \({\sigma }_{xy}^{A}\) to vanish when the Néel vector is perpendicular to one of the diagonals of the hexagonal lattice. Our calculations reveal that the angular dependence of the AHC is well described by \({\sigma }_{xy}^{A}\propto \cos (3\theta )\). Furthermore, the AHCs of the two enantiomers are equal in magnitude but opposite in sign for all in-plane Néel-vector orientations, satisfying \({\sigma }_{xy}^{A}\left( {C}_{L},\theta \right) =-{\sigma }_{xy}^{A}\left( {C}_{R},\theta \right)\), as shown in Fig.~\ref{fig:2}(d) and (e).

\begin{figure}[t]
\centering
\includegraphics[width=0.85\columnwidth]{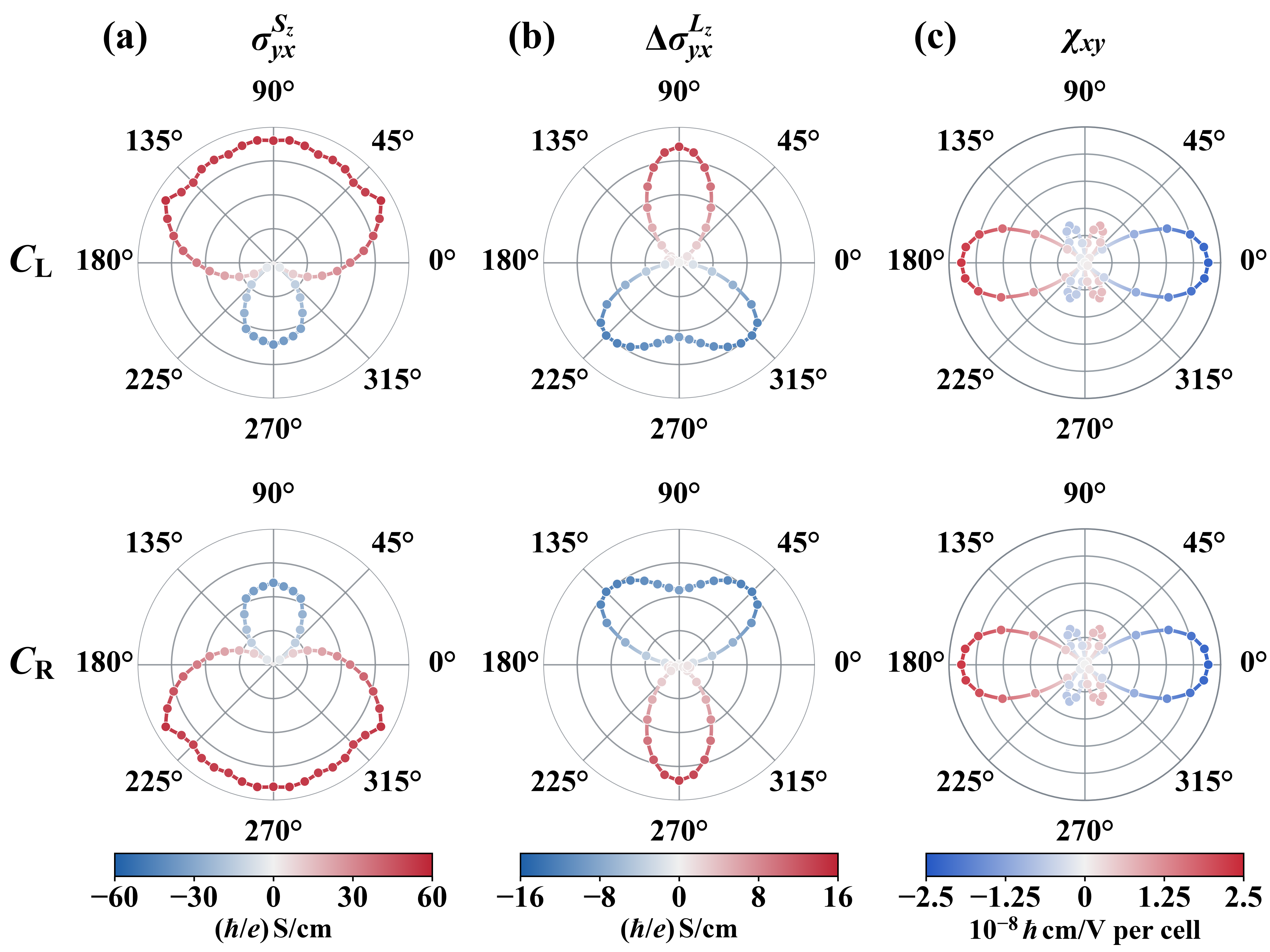}
\caption{Angular dependence of the (a) total spin Hall conductivity, (b) orbital Hall conductivity, and (c) Rashba-Edelstein susceptibility on the in-plane Néel-vector orientation in the left-handed (top row) and right-handed (bottom row) enantiomers of V\textsubscript{1/3}NbS\textsubscript{2}. The OHC is shown relative to its value at \(\theta=0^{\circ}\) for each chirality. The REE susceptibility is normalized per crystallographic unit cell.}
\label{fig:3}
\end{figure}

Spin and orbital Hall transport, which play important roles in charge--spin interconversion for altermagnetic spintronics, can also be controlled by crystal handedness~\cite{ref30,ref31}. Both the spin Hall conductivity (SHC) and orbital Hall conductivity (OHC) can be decomposed into time-reversal-even (\(\mathcal{T}\)-even) and time-reversal-odd (\(\mathcal{T}\)-odd) components~\cite{ref32,ref33,ref34}. Analogous to the AHC, the \(\mathcal{T}\)-even contributions to the SHC and OHC are determined by the Brillouin-zone integrals of the corresponding spin and orbital Berry curvatures over occupied electronic states~\cite{ref31},
\begin{equation}
\thinmuskip=2mu\medmuskip=2mu\thickmuskip=3mu
{\Omega }_{n,ij}^{{X}_{k},even}\left( \mathbf{k},\theta \right) =-2\operatorname{Im}  \sum_{m\ne n} \frac{\left\langle n\left| {\hat{J}}_{i}^{{X}_{k}}\right| m\right\rangle \left\langle m\left| {\hat{v}}_{j}\right| n\right\rangle }{{\left( {\varepsilon }_{n}-{\varepsilon }_{m}\right) }^{2}}.
\label{eq:berry-even}
\end{equation}
Here \({\hat{J}}_{i}^{{X}_{k}}=\frac{1}{2}\left\{ {\hat{v}}_{i},{\hat{X}}_{k}\right\}\) denotes the spin (\({\hat{X}}_{k}={\hat{S}}_{k}\)) or orbital (\({\hat{X}}_{k}={\hat{L}}_{k}\)) angular momentum current operator along the \textit{i} direction, with \textit{k} specifying the angular momentum polarization direction. Upon reversal of the crystal handedness via the \(\mathcal{PT}\) operation, \({\hat{J}}_{i}^{{X}_{k}}\) changes sign, whereas \({\hat{v}}_{j}\) remains invariant. Furthermore, the antiunitary nature of \(\mathcal{PT}\) introduces complex conjugation, which preserves the real part of the matrix-element product but reverses its imaginary part. Combining these two effects, the imaginary part of the matrix-element product is preserved between the two enantiomers, \(\operatorname{Im}  [\left\langle n\left| {\hat{J}}_{i}^{{X}_{k}}\right| m\right\rangle \left\langle m\left| {\hat{v}}_{j}\right| n\right\rangle ]=\operatorname{Im} [\left( \left\langle \bar{n}\left| -{\hat{J}}_{i}^{{X}_{k}}\right| \bar{m}\right\rangle \left\langle \bar{m}\left| {\hat{v}}_{j}\right| \bar{n}\right\rangle \right)^{*}]\). Therefore, the \(\mathcal{T}\)-even components of the spin and orbital Berry curvatures remain invariant at every \textbf{\textit{k}} point upon reversal of the crystal handedness, as shown in \textbf{Figs.~S6 and S7.} Consequently, the \(\mathcal{T}\)-even SHC and OHC satisfy \({\sigma }_{ij}^{{X}_{k},\mathrm{even}}\left( {C}_{L},\theta \right) ={\sigma }_{ij}^{{X}_{k},\mathrm{even}}\left( {C}_{R},\theta \right)\).

The \(\mathcal{T}\)-odd contributions to the SHC and OHC originate from the Fermi-surface response and can be described by the Kubo linear-response formalism. Within the constant-broadening approximation, the corresponding \(\mathcal{T}\)-odd Berry-curvature-like term is expressed as~\cite{ref34}
\begin{equation}
\resizebox{\columnwidth}{!}{$\displaystyle
\Omega_{ij}^{X_k,\mathrm{odd}}(\mathbf{k},\theta)=-\Gamma^2\sum_{n,m}
\frac{\operatorname{Re}\bigl[\langle n|\hat J_i^{X_k}|m\rangle
\langle m|\hat v_j|n\rangle\bigr]}
{\bigl[(E_F-\varepsilon_n)^2+\Gamma^2\bigr]
 \bigl[(E_F-\varepsilon_m)^2+\Gamma^2\bigr]},
$}
\label{eq:berry-odd}
\end{equation}
where \(\Gamma\) denotes the electronic scattering broadening. Unlike the \(\mathcal{T}\)-even contributions, which depend on the imaginary part of the matrix-element product, the \(\mathcal{T}\)-odd contributions depend on its real part. Upon reversing the crystal handedness, the real part of the matrix-element product satisfies \(\operatorname{Re}  [{\left\langle n\left| {\hat{J}}_{i}^{{X}_{k}}\right| m\right\rangle }_{{C}_{L}}{\left\langle m\left| {\hat{v}}_{j}\right| n\right\rangle }_{{C}_{L}}]=-\operatorname{Re} [{\left\langle \bar{n}\left| {\hat{J}}_{i}^{{X}_{k}}\right| \bar{m}\right\rangle }_{{C}_{R}}{\left\langle \bar{m}\left| {\hat{v}}_{j}\right| \bar{n}\right\rangle }_{{C}_{R}}]\). Consequently, the \(\mathcal{T}\)-odd Berry-curvature-like term reverses sign at every k point, satisfying \({\Omega }_{ij}^{{X}_{k},\mathrm{odd},{C}_{L}}\left( \mathbf{k},\theta \right) =-{\Omega }_{ij}^{{X}_{k},\mathrm{odd},{C}_{R}}\left( \mathbf{k},\theta \right)\), as shown in \textbf{Figs.~S6 and S7}. Therefore, the \(\mathcal{T}\)-odd SHC and OHC reverse sign between the two enantiomers, \({\sigma }_{ij}^{{X}_{k},\mathrm{odd}}\left( {C}_{L},\theta \right) =-{\sigma }_{ij}^{{X}_{k},\mathrm{odd}}\left( {C}_{R},\theta \right) .\)

For V\textsubscript{1/3}NbS\textsubscript{2}, its \({g}_{2z}\) symmetry restricts the third-rank SHC and OHC tensors to 13 symmetry-allowed components each, for both their \(\mathcal{T}\)-even and \(\mathcal{T}\)-odd contributions, as summarized in \textbf{Table }\textbf{S}\textbf{2}. Upon rotating the Néel vector within the \textit{ab}-plane, the \(\mathcal{T}\)-even and \(\mathcal{T}\)-odd contributions exhibit 180\ensuremath{^{\circ}} periodicity and antiperiodicity, respectively. Furthermore, the \(\mathcal{T}\)-even contributions remain unchanged upon reversing the crystal handedness, whereas the \(\mathcal{T}\)-odd contributions reverse sign (see \textbf{Supporting Information}). Consequently, the total SHC and OHC responses of the two enantiomers are related by a 180\ensuremath{^{\circ}} rotation of the Néel vector, as illustrated in Fig.~\ref{fig:3}, satisfying \({\sigma }_{ij}^{{X}_{k},\mathrm{tot}}\left( {C}_{L},\theta +{180}^{\circ }\right) ={\sigma }_{ij}^{{X}_{k},\mathrm{tot}}\left( {C}_{R},\theta \right)\).

In the \(\mathcal{T}\)-odd SHC and OHC calculations, an electronic scattering broadening of \(\Gamma =4.6\,\mathrm{meV}\), estimated from the experimentally measured electrical resistivity, was used~\cite{ref15}. For SHC, the \({\sigma }_{yz}^{{S}_{x}}\) and \({\sigma }_{xz}^{{S}_{y}}\) components exhibit the largest total magnitudes, reaching approximately \(150\frac{\hbar }{e}\frac{S}{cm}\), which is of the same order of magnitude as those reported for Ni\textsubscript{1/3}TaS\textsubscript{2}~\cite{ref18} and Dirac nodal-line semimetals~\cite{ref35}. For the OHC, the \(\mathcal{T}\)-even contribution consists of an SOC-independent component arising from momentum-dependent orbital hybridization and an SOC-induced component. The SOC-independent contribution remains unchanged under Néel-vector rotation, whereas the SOC-induced contribution can vary with its orientation. Our calculations yield total OHC values exceeding \(500\frac{\hbar }{e}\frac{S}{cm}\) for certain tensor components, comparable in magnitude to those reported for transition-metal systems~\cite{ref36}. The OHC is dominated by the SOC-independent contribution, resulting in a weak dependence on the Néel-vector orientation, with variations typically on the order of \(10\,\left( \hbar /e\right) \,\mathrm{S}/\mathrm{cm}\).

\begin{figure}[t]
\centering
\includegraphics[width=0.75\columnwidth]{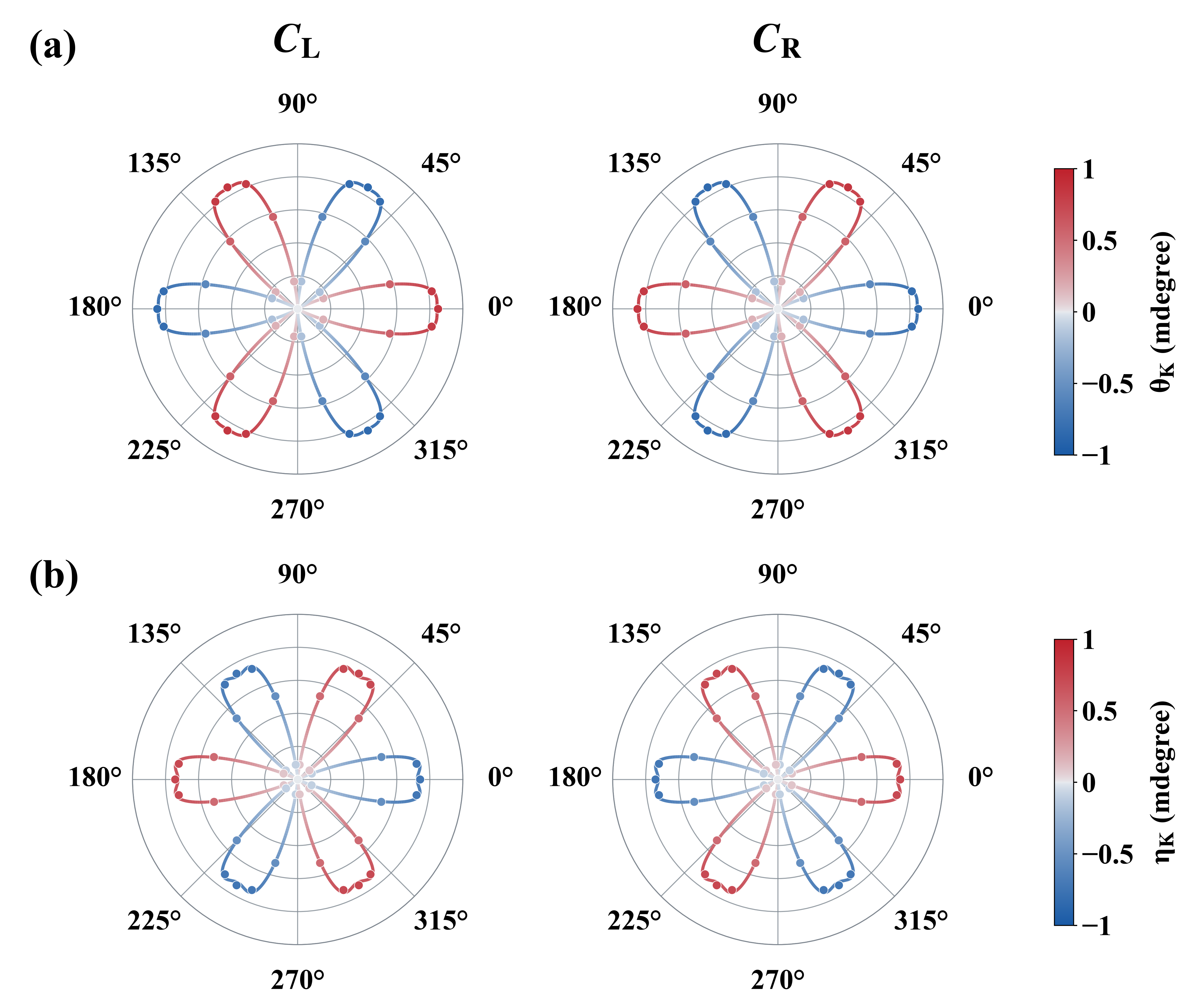}
\caption{\textbf{Magneto-optical Kerr effect in V}\textbf{\textsubscript{1/3}}\textbf{NbS}\textbf{\textsubscript{2}}\textbf{.} (a) Kerr rotation angle \textit{\ensuremath{\theta}}\textit{\textsubscript{K}} at photon energy \(\hbar\omega=3.6\,\mathrm{eV}\) and (b) Kerr ellipticity \(\eta_K\) at \(\hbar\omega=3.3\,\mathrm{eV}\) as functions of the in-plane Néel vector orientation for the left- and right-handed enantiomers.}
\label{fig:4}
\end{figure}

In addition to the spin and orbital Hall effects, charge-spin interconversion can also occur through the Rashba--Edelstein effect (REE), which generates a nonequilibrium spin accumulation in response to an applied electric field~\cite{ref37,ref38}. Like the spin and orbital Hall effects, the REE susceptibility also comprises both \(\mathcal{T}\)-even and \(\mathcal{T}\)-odd contributions. Within the Kubo linear-response formalism, the REE is governed by the matrix-element product \(\left\langle n\left| {\hat{S}}_{i}\right| m\right\rangle \left\langle m\left| {\hat{v}}_{j}\right| n\right\rangle\)~\cite{ref39}. Upon reversal of crystal handedness via the \(\mathcal{PT}\) operation, the spin operator \({\hat{S}}_{i}\) changes sign, whereas the velocity operator \({\hat{v}}_{j}\) remains invariant. Since the \(\mathcal{T}\)-even and \(\mathcal{T}\)-odd REE contributions depend on the real and imaginary parts of this product, respectively, the \(\mathcal{T}\)-even contribution reverses sign, whereas the \(\mathcal{T}\)-odd contribution remains unchanged, satisfying \({\chi }_{ij}^{S,\mathrm{even}}\left( {C}_{L},\theta \right) =-{\chi }_{ij}^{S,\mathrm{even}}\left( {C}_{R},\theta \right)\) and \({\chi }_{ij}^{S,\mathrm{odd}}\left( {C}_{L},\theta \right) ={\chi }_{ij}^{S,\mathrm{odd}}\left( {C}_{R},\theta \right)\).

In V\textsubscript{1/3}NbS\textsubscript{2}, the \({g}_{2z}\) symmetry restricts the second-rank REE susceptibility tensor to five symmetry-allowed components. As the Néel vector rotates within the \textit{ab}-plane, the \(\mathcal{T}\)-even and \(\mathcal{T}\)-odd contributions exhibit a 180\ensuremath{^{\circ}} periodicity and antiperiodicity, respectively. Our first-principles calculations reveal that the magnitudes of the \(\mathcal{T}\)-even and \(\mathcal{T}\)-odd contributions are on the order of 10\textsuperscript{-10} and 10\textsuperscript{-}\textsuperscript{8} \(\hbar \,\mathrm{cm}/\mathrm{V}\) per crystallographic unit cell, respectively. Consequently, the total REE susceptibility is dominated by the \(\mathcal{T}\)-odd contribution and closely follows its angular dependence. The calculated REE susceptibility is comparable to that of Ni\textsubscript{1/3}TaS\textsubscript{2}~\cite{ref18}.

We next investigated the influence of crystal handedness on the Kerr and Faraday effects, which describe changes in the polarization state of light upon reflection and transmission, respectively~\cite{ref40}. The complex Kerr angle is expressed as~\cite{ref41}
\begin{equation}
\resizebox{\columnwidth}{!}{$\displaystyle
\Phi_K(\omega)=\theta_K(\omega)+i\eta_K(\omega)\simeq-\frac{\sigma_{ij}^{A}(\omega)}
{\sigma_d(\omega)\sqrt{1+i\sigma_d(\omega)/(\varepsilon_0\omega)}}
$}
\label{eq:kerr}
\end{equation}
Here, \({\theta }_{K}\) and \({\eta }_{K}\) denote the Kerr rotation and ellipticity, respectively. \({\sigma }_{ij}^{A}\left( \omega \right)\) and \({\sigma }_{d}\left( \omega \right)\) represent the frequency-dependent anomalous Hall conductivity and the average longitudinal optical conductivity, respectively. As discussed above, reversing the crystal handedness changes the sign of \({\sigma }_{ij}^{A}\left( \omega \right)\), and a previous study established that changing chirality leaves \({\sigma }_{d}\left( \omega \right)\) unchanged \cite{ref42}. Therefore, the Kerr rotation and ellipticity of the two enantiomers have equal magnitudes but opposite signs, satisfying \({\theta }_{K}\left( {C}_{L},\omega ,\theta \right) =-{\theta }_{K}\left( {C}_{R},\omega ,\theta \right)\) and \({\eta }_{K}\left( {C}_{L},\omega ,\theta \right) =-{\eta }_{K}\left( {C}_{R},\omega ,\theta \right)\).

The complex Faraday angle is given by
\begin{equation}
\resizebox{\columnwidth}{!}{$\displaystyle
\Phi_F(\omega)=\theta_F(\omega)+i\eta_F(\omega)\simeq\frac{d\,\sigma_{ij}^{A}(\omega)}
{2\varepsilon_0c\sqrt{1+i\sigma_d(\omega)/(\varepsilon_0\omega)}}
$}
\label{eq:faraday}
\end{equation}
where \(d\) is the sample thickness and \(c\) is the speed of light in vacuum. Like the Kerr effect, both the Faraday rotation \({\theta }_{F}\) and ellipticity \({\eta }_{F}\) reverse sign upon reversal of the crystal handedness.

For V\textsubscript{1/3}NbS\textsubscript{2}, the \({g}_{2z}\) symmetry allows only one independent antisymmetric component of the anomalous Hall conductivity, \({\sigma }_{xy}^{A}=-{\sigma }_{yx}^{A}\). Consequently, Kerr and Faraday responses arise only from the \(z\) component of the light propagation direction. Furthermore, \({g}_{6z}\) symmetry imposes a 120\ensuremath{^{\circ}} periodicity on these responses upon in-plane rotation of the Néel vector, as shown in Fig.~\ref{fig:4}. When the Néel vector is aligned along a diagonal of the hexagonal lattice, our calculations yield maximum magnitudes of approximately 1\,mdeg for both Kerr rotation and ellipticity and 0.1\,deg/\ensuremath{\mu}m for both Faraday rotation and ellipticity per unit length. Despite their relatively modest magnitudes, these magneto-optical responses exhibit a pronounced chirality dependence, providing an optical means for distinguishing the two enantiomers.

In summary, we have elucidated how the interplay among exchange coupling, DMI, and magnetic anisotropy governs the competition between collinear altermagnetism and helimagnetism in intercalated TMDs, T\textsubscript{1/3}MX\textsubscript{2}. Our first-principles calculations reveal that even a weak sixfold basal-plane magnetic anisotropy can play a decisive role in magnetic ground-state selection, suppressing DMI-induced helical order and stabilizing collinear altermagnetism in V\textsubscript{1/3}NbS\textsubscript{2}. We demonstrate chirality-dependent electronic and magneto-optical responses upon reversal of crystal handedness, which can be further tuned by reorienting the basal-plane Néel vector. Our findings establish crystal handedness and Néel-vector orientation as complementary degrees of freedom for controlling altermagnetic responses and identify magnetic intercalated TMDs as a promising platform for exploring chirality-dependent altermagnetic phenomena.

\begin{acknowledgments}
This work was supported by the U.S. Department of Energy, Office of Science, Basic Energy Sciences, under Award No. DE-SC0026862. The computational work used the Expanse cluster at the San Diego Supercomputer Center through allocation DMR160045 from the Advanced Cyberinfrastructure Coordination Ecosystem: Services \& Support (ACCESS) program.\par
\end{acknowledgments}

\bibliography{references}

\end{document}